\documentclass[prb,twocolumn,superscriptaddress]{revtex4-2}
\usepackage[resetlabels]{multibib}
\usepackage{graphicx,amsmath,amssymb,amsfonts,verbatim,dsfont,color}
\usepackage{bbm, bm, latexsym}
\usepackage{hyperref}
\usepackage[us]{datetime}
\usepackage{tikz,soul}
\usepackage{subfigure}

\definecolor{lime}{HTML}{A6CE39}
\DeclareRobustCommand{\orcidicon}{%
	\begin{tikzpicture}
	\draw[lime, fill=lime] (0,0)
	circle [radius=0.16]
	node[white] {{\fontfamily{qag}\selectfont \tiny ID}};
	node[white] {{\fontfamily{cmr}\selectfont \tiny ID}}
	\draw[white, fill=white] (-0.0625,0.095)
	circle [radius=0.007];
	\end{tikzpicture}
	\hspace{-2mm}
}

\foreach \x in {A, ..., Z}{%
	\expandafter\xdef\csname 
orcid\x\endcsname{\noexpand\href{https://orcid.org/\csname 
orcidauthor\x\endcsname}{\noexpand\orcidicon}}
}

\newcommand{\kp}{$k\cdot p$ }

\newcommand{\thetitle}{High Chern numbers from gapped nodal loops in 
magnetic semiconductor quantum wells}
\begin{document}

\title{\thetitle}
\author{Tomasz~Dietl\orcidB}
\email{dietl@MagTop.ifpan.edu.pl}
\affiliation{International Research Centre MagTop, Institute of 
Physics, Polish Academy of Sciences, Aleja Lotnikow 32/46, PL-02668 
Warsaw, Poland}
\author{Cezary~\'Sliwa\orcidA}
\affiliation{International Research Centre MagTop, Institute of 
Physics, Polish Academy of Sciences, Aleja Lotnikow 32/46, PL-02668 
Warsaw, Poland}
\author{Ignacy W. Chrzanowski}
\affiliation{International Research Centre MagTop, Institute of 
Physics, Polish Academy of Sciences, Aleja Lotnikow 32/46, PL-02668 
Warsaw, Poland}
\affiliation{Faculty of Physics and Astronomy, Adam Mickiewicz 
University,  ulica Uniwersytetu Poznańskiego 2, PL-61614 Pozna\'n, 
Poland}

\begin{abstract}
We predict quantum anomalous Hall phases with Chern numbers up to 
${\cal{C}} = 5$ in magnetically doped HgTe quantum wells (QWs). By 
extending the Bernevig-Hughes-Zhang model, we demonstrate that 
momentum-dependent coupling between light- and heavy-hole states 
opens a gap along a nodal loop, generating an additional contribution 
of magnitude two to the Chern number. Employing both eight-band 
envelope-function and $sp^3$ tight-binding methods, we determine the 
topological phases of Cr- and Mn-doped HgTe quantum wells as 
functions of well thickness, magnetic ion concentration, and spin 
polarization. We identify phases with ${\cal{C}} = 0, 1, 3,$ and $5$. 
Particularly robust is the ${\cal{C}} = 3$ phase, which persists over 
a broad range of well thicknesses and exhibits calculated band gaps 
reaching 20\,meV. The predicted ferromagnetic coupling between Cr 
ions in HgTe opens prospects for realizing these high-Chern-number 
phases at zero external magnetic field. Implications for other 
transition-metal dopants and magnetically doped $\alpha$-Sn quantum 
wells are also discussed.
\end{abstract}

\date{\today}
\maketitle

{\it Introduction}. The discovery of the quantum anomalous Hall effect 
(QAHE) in (Bi,Sb,Cr)$_2$Te$_3$ \cite{Chang:2013_S} and 
(Bi,Sb,V)$_2$Te$_3$ \cite{Chang:2015_NM} thin films and the subsequent 
demonstration of their applicability as resistance 
\cite{Okazaki:2022_NP,Patel:2024_NE,Rodenbach:2025_NE} and current 
\cite{Rodenbach:2025_NE} standards constitute a major step in quantum 
metrology \cite{Chang:2023_RMP}. Moreover, as with other phenomena 
relevant to metrology, studies of quantum Hall resistances with 
precision beyond the state of the art and with enhanced coupling to, 
for instance, vacuum quantum fluctuations \cite{Enkner:2025_N} may play 
a role in the search for new physics \cite{Ye:2024_PRL}. In this 
context, particularly appealing is the proximity to topological 
(discontinuous) phase transitions offering valuable prospects in 
quantum sensing \cite{Sarkar:2022_PRL}. 


In this work we predict theoretically the presence of a QAHE with the 
Chern number up to ${\cal{C}} = 5$ in  single quantum 
wells (QWs) of zinc-blende topological  mercury chalcogenides 
doped various 3$d$ transition metals. 
In bulk HgTe, the gap is zero at the Brillouin zone center, and the band 
structure is inverted, i.e., the $s$-type states reside below states of 
the $p$-type character, which form the lowest conduction band and the 
uppermost valence band \cite{Piotrzkowski:1965_pssb}.  
However, in 
narrow QWs with the thickness $d_{\text{QW}} \lesssim 6$\,nm, 
confinement shifts the $s$-type states above the $p$-type states 
\cite{Novik:2005_PRB,Konig:2007_S}. 
In agreement with previous works 
\cite{Liu:2008_PRL,Sliwa:2024_PRB}, we find that the exchange splitting 
of bands, driven by spin-polarized transition metal (TM) ions, can lead 
to band inversion in one spin channel, which results in a change in 
${\cal{C}}$ from 0 to 1. Surprisingly, our results predict additional 
topological phase transitions: ${\cal{C}}$ switches from 0 to 3 as a 
function of the TM magnetization and, at constant magnetization, 
${\cal{C}}$  changes from $1$ to $3$ and then to 5 when varying 
$d_{\text{QW}}$. We demonstrate, by extending the Bernevig-Hughes-Zhang 
(BHZ) model \cite{Bernevig:2006_S}, that the contribution ${\cal{C}} =2 
$ to the total Chern number results from the presence of a gapped nodal 
loop arising from coupling between light- and heavy-hole subbands.  By 
employing the envelope function \kp formalism with eight bands and the 
$sp^3$ tight-binding approximation, both adapted for the QW case, we 
obtain the quantitative and experimentally relevant phase diagrams, 
which also show that the predicted topological invariant ${\cal{C}} = 
3$ is particularly robust, as it occurs in a region with a large 
exchange-induced gap.  This fact, together with a relatively low value 
of the effective dielectric constant $\epsilon_s \lesssim 20$ and a 
large energy separation between impurity levels 
\cite{Dietl:2023_PRL,Dietl:2023_PRB}, is expected to result in a better 
thermal and current stability of quantized resistance compared with 
Bi-Sb chalcogenides. In fact,  QWs of HgTe and (Hg,Mn)Te have already 
demonstrated their potential for QHE metrology, showing a wide $R_{yx} 
= h/e^2$ plateau, which emerges at relatively low magnetic fields 
\cite{Yahniuk:2021_arXiv,Shamim:2020_SA}.



{\it Transition metals in HgTe and related systems.} 
In the present context there are three key properties of magnetic 
impurities: (i) the position of states derived from partly filled 
magnetic shells; (ii) exchange coupling between band carriers and 
localized spins and (iii) exchange interactions among localized spins. 
We discuss these issues based on experimental diagrams showing the 
position of states derived from open $3d$ shells of 
cation-substitutional TM ions in mercury chalcogenides 
\cite{Dietl:1994_HB,Bonanni:2021_HB} and taking into account 
information on exchange interactions in these compounds 
\cite{Sliwa:2024_PRB,Serre:1982_Pr,Lewicki:1988_PRB,Kacman:2001_SST,Sliwa:2021_PRB,Cuono:2024_PRB}. 
According to the accumulated data:\\
(i) There is a downward shift of the neutrality point by 0.7\,eV on 
going from HgTe via HgSe to $\beta$-HgS.\\
(ii) Sc, Ti, and V form  resonant donor states that will pin the Fermi 
level high in the conduction band, making it difficult to shift the 
Fermi level into the QW band gap.\\
(iii) The Cr$^{2+}$/Cr$^{3+}$ donor level is 0.3~eV below the valence 
band top in HgTe leading to a relatively large $p$-$d$ kinetic exchange 
energy $N_0\beta$, which may lead to either Kondo compensation of the 
magnetic moments in the impurity limit or to giant exchange splittings 
of QW subbands, when the Cr spin polarization becomes significant. In 
the expected $d^4$, $S = 2$ configuration, theory predicts 
ferromagnetic Cr--Cr superexchange interactions accompanied by 
antiferromagnetic coupling for some Cr pairs. The Cr$^{2+}$/Cr$^{3+}$ 
donor level lies in the conduction band in HgSe and $\beta$-HgS. \\
(iv) The Mn$^{2+}$/Mn$^{3+}$ donor level lies deep in the valence band, 
whereas the  Mn$^{1+}$/Mn$^{2+}$ acceptor state lies high in the 
valence band, resulting in the $d^5$, $S = 5/2$ configuration and a 
moderate $N_0\beta$ value. Antiferromagnetic superexchange dominates in 
(II,Mn)VI compounds.\\
(v)  The Fe$^{2+}$/Fe$^{3+}$ donor level lies slightly below the 
neutrality point in HgTe but in the conduction band in HgSe and 
$\beta$-HgS; the $d^6$ configuration of Fe dopants in HgTe results in 
the Van Vleck paramagnetism meaning that high magnetic fields are 
necessary to generate exchange splittings of bands;\\
(vi) Co, Ni, and Cu, similarly to Mn, form isoelectronic impurities in 
mercury chalcogenides, except for Cu in HgTe, which acts as a resonant 
acceptor; a large magnitude of $N_0\beta$ and antiferromagnetic 
superexchange are expected for Co spins. \\
(vii) Substitution of heavy Hg atoms by light 3$d$ TM elements results 
in a rapid upward shift of $s$-type bands, which means that doping 
levels below 10\% are relevant for QAHE and related phenomena.

Our theoretical formalism can be directly applied for QWs of 
$\alpha$-Sn \cite{Paul:1990_SST}. However, taking Ge as a reference, 
one can expect that TM dopants do not act as isoelectronic impurities, 
making it difficult to control magnetic and electrical properties 
independently. Therefore, interfacing $\alpha$-Sn with magnetic 
insulators \cite{Xu:2013_PRL}, such as paramagnetic (Cd,Mn)Te 
\cite{Polaczynski:2024_MT} or ferromagnetic (Zn,Cr)Te 
\cite{Watanabe:2019_APL} might enable the combination of topology and 
magnetism in this elemental semiconductor. 

The above overview, together with advances in the growth of (Hg,Mn)Te 
QWs \cite{Shamim:2020_SA} and the observation of ferromagnetism in 
(Zn,Cr)Te interfacing a topological structure \cite{Watanabe:2019_APL}, 
indicate that Mn- and Cr-containing HgTe QWs are particularly promising 
materials in the present context. As already noted \cite{Liu:2008_PRL}, 
an external magnetic field must be applied to polarize the Mn spins in 
(II,Mn)VI compounds, in which antiferromagnetic interactions make an 
average spin polarization $\langle S\rangle$ per magnetic ion smaller 
than the value expected from the paramagnetic Brillouin function for $S 
= 5/2$ \cite{Lewicki:1988_PRB}. In  contrast, ferromagnetic coupling 
between Cr spins will make $|\langle S\rangle|$ larger than predicted 
by the Brillouin function or even nonzero in the absence of an external 
magnetic field at sufficiently low temperatures.

{\it {Theoretical models and parameters}}. As previously 
\cite{Sliwa:2024_PRB,Dietl:2023_PRL,Dietl:2023_PRB}, we employ the 
eight-band envelope function \kp method   with Kane's momentum matrix 
element $P$ and parameters describing coupling to remote bands, 
$\gamma_i$ and $F$,  proposed earlier \cite{Novik:2005_PRB}. 
It is assumed that TM ions increase the band gap $E(\Gamma_6) - 
E(\Gamma_8)$ twice faster than Cd, and in addition to the $sp$-$d$ 
exchange splitting, the upward shift of the valence band by the $p$-$d$ 
hybridization is taken into account in the case of Cr 
\cite{Sliwa:2024_PRB}.  Since the positions of the Fermi and TM $d$ 
levels do not change across the structure, the same values of 
$N_0\beta$ are assumed for QWs and barriers, i.e., $N_0\beta = -1.8$ 
and -0.7\,eV for the Cr and Mn doping, respectively, together with 
$N_0\alpha = 0.3$\,eV in both cases 
\cite{Sliwa:2024_PRB,Autieri:2021_PRB,Kossut:2010_B}.  The Wilson-type 
regularization is implemented \cite{Sliwa:2024_PRB} and the appropriate 
operator ordering at the interfaces is taken into account 
\cite{Dietl:2023_PRB,Novik:2005_PRB}.

Furthermore, we adopt the $sp^3$ tight-binding approximation (TBA) for the QW, 
 which ensures by construction the required periodicity of the 
band structure $E(k)$ and properly accounts for the D$_{2d}$ symmetry 
of the QW, employing the literature parameters for HgTe and CdTe 
\cite{Tarasenko:2015_PRB}.  In order to describe exchange coupling to 
TM ions, we adopt atomic values for the intra-atomic exchange integrals 
$J_{sd}$ and $J_{pd}$, whereas the inter-atomic $p$-$d$ energies are 
chosen to reproduce the heavy-hole spin splitting at $k=0$ consistent 
with the $N_0\beta$ values quoted above \cite{Sliwa:2024_PRB}. 
Furthermore, to check the sensitivity of the results to the TBA 
implementation we assume the same spin-orbit energies for cations and 
anions,  and determine the TBA 
energies \cite{TBA_parameters} so as to reproduce the experimental 
values of \kp parameters for HgTe and CdTe 
\cite{Novik:2005_PRB,Uchida:1976_JPSJ,Said:1990_pssb} subject to 
constraints on the contribution of $s$-type and $p$-type wave functions 
to $\Gamma_6$ and $\Gamma_7$ bands at $k=0$. 

The numerically efficient plaquette method \cite{Fukui:2005_JPSJ} or the Kubo formalism  
\cite{Thouless:1982_PRL}, particularly useful in the polar coordinates,  
serve to determine the Chern number ${\cal{C}}$. No strain effects are 
included in the computations but they certainly constitute a worthwhile 
tool to tune the topological phases. 

{\it Extended BHZ model.}
Before presenting results of computations within multiband models, 
containing typically 400 QW subbands, we consider and extend the 
four-subband BHZ model. The starting point is the eight-band Kane 
Hamiltonian $H_{\text{K}}$ in the wave function basis employed by 
Winkler \cite{Winkler:2003_B} with $k_z = -i\partial_z$, where the $z$ 
axis is perpendicular to the QW plane. Within the BHZ model 
\cite{Bernevig:2006_S,Liu:2008_PRL} one considers the ground state 
electron-like and heavy-hole-like QW subbands, E$_1$ and H$_1$, forming  
the lowest conduction subband and the uppermost valence subband, 
respectively in the narrow QW.  As implied by $H_{\text{K}}$  and 
expected from symmetry, the $s_{\pm 1/2}$-type component in the wave 
functions of the E$_1$ subband is coupled to $p_{\pm 3/2}$-type wave 
function of the H$_1$ subband with the same spin projection through a 
term linear in the in-plane wave vector $\vec{k}$, 
so that the four-band Hamiltonian for the spin up and spin down 
sectors becomes a block diagonal matrix, $H = h(\vec{k})\bigoplus h^\dag(-\vec{k})$, where 
$h(\vec{k}) = d_0I + d_i\sigma^{(i)}$,
with $I$ and $\sigma^{(i)}$ are the identity and Pauli matrices 
respectively, and in form ensuring the periodicity in the reciprocal
space for the lattice parameter $a_0 = 1$,
\begin{eqnarray} 
d_0 = [E_1(k) + H_1(k)]/2;\\
d_1 = -\lambda \sin k_x;  d_2 = \lambda \sin k_y;\\
d_3 = \mu + t(2-\cos k_x -\cos k_y),
\end{eqnarray} 
where $\lambda> 0$, $t>0$, and $\mu =[E_1(k=0)-H_1(k=0)]/2$. 

Now by employing the plaques' method \cite{Fukui:2005_JPSJ}  for 
$-\pi\leq k_i \leq \pi$ one obtains ${\cal{C}} = 0$ for $\mu > 0$, 
whereas for the QW thickness large enough that the band arrangement 
becomes inverted, i.e., $-2 < \mu/t <0$, ${\cal{C}} = \pm 1$ for the 
spin down and spin up sectors, respectively. 

Since the predominant coupling between band carriers and localized 
spins is antiferromagnetic $p$-$d$ kinetic exchange 
\cite{Sliwa:2024_PRB,Autieri:2021_PRB,Kacman:2001_SST}, in the presence 
of spin polarization of the TM ions and with increasing QW width 
$d_{\text{QW}}$, the band inversion occurs first in the spin-down 
sector. Accordingly, the QAHE with ${\cal{C}} = +1$ was predicted 
\cite{Sliwa:2024_PRB},  i.e., with the hole-like sign of the quantized 
Hall resistance $\rho_{yx} > 0$, as observed in Bi-Sb chalcogenides 
\cite{Chang:2013_S}. In agreement with this insight, a negative sign of  
${\cal{C}}$ is expected for (Pb,Sn)Se/(Pb,Eu)(S,Se) QWs 
\cite{Majewski:2026_arXiv}, where the ferromagnetic $sp$-$f$ potential 
exchange prevails \cite{Dietl:1994_PRB} due to weak $sp$-$f$ 
hybridization.  

In the vicinity of the topological phase transition, i.e., at 
$E_1(k=0)-H_1(k=0)\approx 0$ the physics at the Fermi level is  indeed 
dominated by E$_1$ and H$_1$ subbands. The question then arises as to 
what happens if, with a further increase of $d_{\text{QW}}$, E$_1$ 
moves not only below H$_1$, but also below the H$_2$ subband. Since the 
wave function of the E$_1$ subband is even with respect to $z$, whereas 
that of the H$_2$ subband is odd, it may appear that these two subbands 
are not coupled. However, zero-point motion in QWs, i.e., a nonzero 
value of $\langle|k_z|\rangle$, means that the E$_1$ subband contains a 
$p_{3/2,\mp 1/2}$ component, whose envelope function is imaginary and 
odd with respect to $z$.  Inspection of $H_{\text{K}}$ reveals coupling 
between light- and heavy-hole subbands, quadratic rather than linear in 
the in-plane wave vector, as required by symmetry. Accordingly,  the 
components $d_i$ are given by 
\begin{eqnarray} 
d_0 = [E_1(k) + H_2(k)]/2; \\
d_1 = -\xi\sin k_x\sin k_y; d_2 = \eta (\sin^2k_x -\sin^2k_y); \\
d_3 = \mu + t(2-\cos k_x -\cos k_y),
\end{eqnarray} 
where $\xi> 0$, $\eta>0$, $t>0$,  $\mu =[E_1(k=0)-H_2(k=0)]/2$. It can 
be checked that for $\mu < 0$  an anticrossing of the two eigenvalues 
results in the formation of a gaped nodal loop or a gaped nodal circle for $\xi = 
2\eta$ with the radius
\begin{equation}
 k_r = [(H_2(k = 0) -  E_1(k = 0)]t/(4\eta^2 + t^2)]^{1/2},
 \end{equation}
and $d_1+ $i$d_2 = $i$\eta k^2\exp($i$2\phi)$. Thus, quadratic light-hole–heavy-hole 
coupling exhibits a phase winding of $4\pi$ 
around the Brillouin-zone center, which, in the band-inverted regime, 
gives rise to a Chern number of magnitude two \cite{Li:2016_PRB}.

Since in a realistic QW the E$_1$ subband couples to both H$_1$ and 
H$_2$ subbands, and the Chern numbers of the same sign, ${\cal{C}} =1$ 
or 2, appear for different spin sectors, a six-subband Hamiltonian has 
to be examined. To be more quantitative, we consider experimentally 
relevant subband dispersions in the presence of cation-substitutional 
magnetic impurities at concentration $x$ and average spin polarization 
per magnetic ion along the growth direction, $\langle S\rangle \equiv \langle S_z\rangle$, 
\begin{eqnarray} 
 E_{1\pm} =  E_{\text{g}} \pm \frac{E_{spd}}{2}  + 
 \frac{\hbar^2}{2m_e}[k^2 + (\frac{\pi}{d_{\text{QW}}})^2] ;\\
H_{1\pm} = \pm \frac{E_{pd}}{2} -\frac{\hbar^2}{2m_0}[(\gamma_1 + 
\gamma_2)k^2 +  \nonumber \\
+(\gamma_1 - 2\gamma_2)(\frac{\pi}{d_{\text{QW}}})^2];\\
H_{2\pm} =  H_{1\pm} - 3\frac{\hbar^2}{2m_0}(\gamma_1 - 
2\gamma_2)(\frac{\pi}{d_{\text{QW}}})^2,
\end{eqnarray}
where we have assumed the deep-well limit and the electron effective 
mass for HgTe $m_e = 0.03m_0$, whereas
\begin{eqnarray}
E_{spd} = -x\langle S\rangle(|a_1|^2N_0\alpha + |a_4|^2N_0\beta/3);\\
E_{pd}= -x\langle S\rangle N_0\beta,
\end{eqnarray} 
where $|a_1|^2$ and $|a_4|^2$ are the fractional contributions of the 
$s_{\pm 1/2}$ and $p_{3/2,\pm 1/2}$ components to the wave function of 
the E$_1$ subband at $k = 0$.

As discussed above, the  $E_{1\pm}$ subbands are coupled to $H_{1\pm}$ 
and $H_{2\mp}$ subbands, respectively. According to the Kane 
Hamiltonian, the relevant matrix elements are given by
\begin{eqnarray} 
R_{13} = -a_1^*P(k_x + \text{i}k_y)/\sqrt{2};\\
R_{46} = \sqrt{3}\frac{\hbar^2}{2m_0}a_4^*[\gamma_2(k_x^2-k_y^2) 
-2\text{i}\gamma_3k_xk_y].
\end{eqnarray} 
The resulting six-subband Hamiltonian becomes $H_{\text{6b}} = h_{\text{3b}}(\vec{k})\bigoplus h_{\text{3b}}^\dag(-\vec{k})$, where 
\begin{equation}
 h_{\text{3b}} = \left[\begin{array}{ccc}
 E_{1+} & R_{13}&R_{46}\\
R_{13}^* & H_{1+}&   0 \\
R_{46}^*&    0  & H_{2-} 
\end{array}\right].
\label{eq:6_bands}
\end{equation}
Here, the two uppermost bands form the conduction band, and the 
remaining four the valence band. In order to ensure the band structure 
periodicity in the two-dimensional Brillouin zone of (001) QWs, we  
implement the $k$ regularization proposed previously 
\cite{Sliwa:2024_PRB}.

\begin{figure}[tb]  
    \includegraphics[width=0.9\columnwidth]{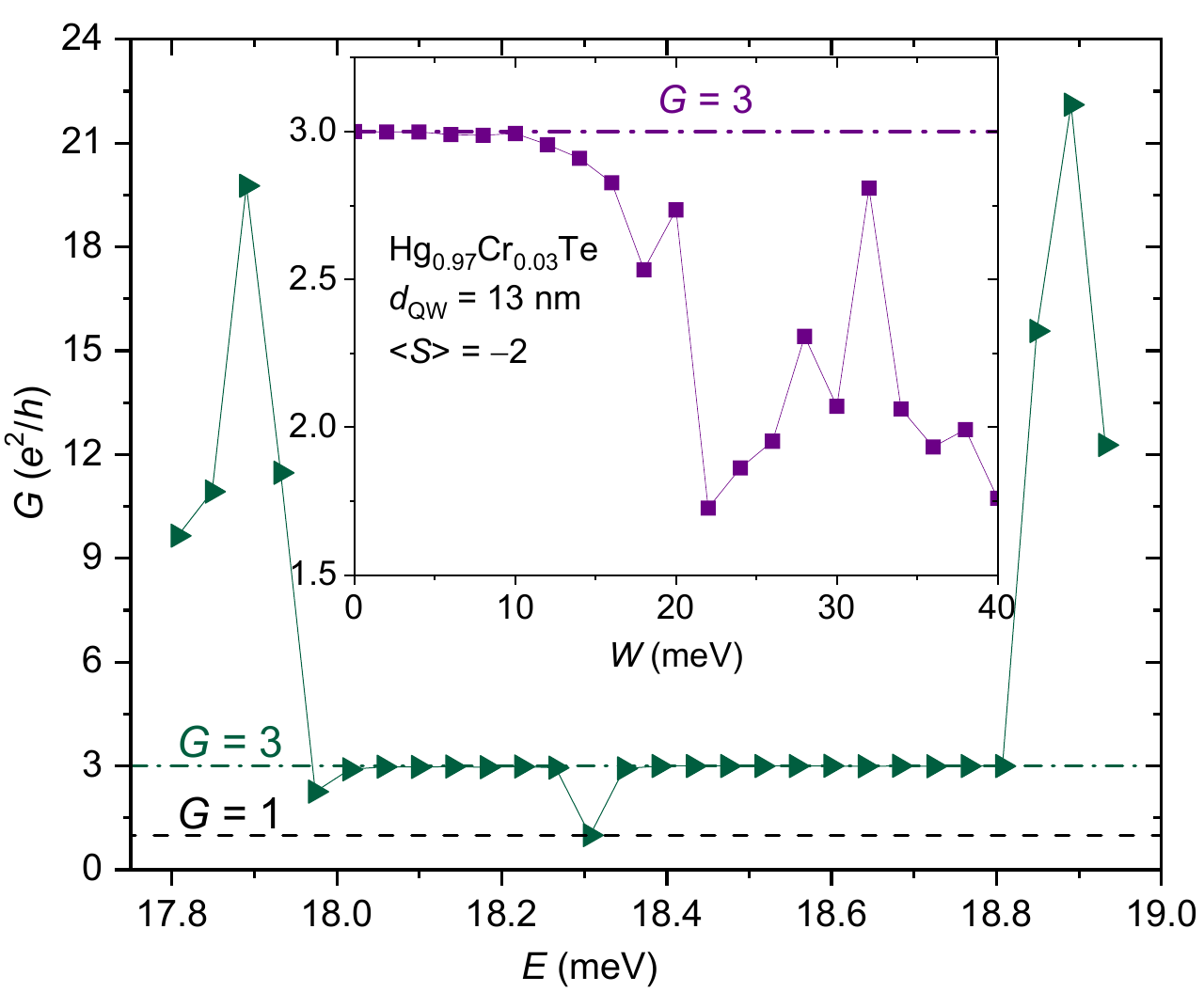}
\caption{Two-terminal conductance $G$ obtained within the extended 
six-band BHZ model for a Hg$_{0.97}$Cr$_{0.03}$Te strip of length $L_x 
= 150a$, width $L_y = 500a$, and QW thickness $d_{\text{QW}} =13$\,nm  
as a function of the Fermi energy for disorder magnitude $W = 10$\,meV. The inset shows 
$G$ vs.~$W$ at energy $E = 18.4$\,meV without averaging over disorder configurations. 
The value $G = e^2/h$ in the middle 
of the topological gap indicates coupling between states at opposite 
edges associated with the nodal loop and giving rise to $G = 2e^2/h$.}
       \label{fig:kwant}
\end{figure}

Within the extended six-subband BHZ model and for the quoted parameters 
we find ${\cal{C}} =3$ for $d_{\text{QW}} \ge 8$\,nm, where the 
E$_{1-}$ subband at $k=0$ is below both H$_{1-}$ and H$_{2-}$ subbands 
forming the conduction band. For $d_{\text{QW}} \le 6.5$\,nm, the 
E$_{1\pm}$ subbands constitute the conduction band and, thus, 
${\cal{C}} =0$. For the intermediate values of  $6.5 < d_{\text{QW}} < 
8 $\,nm the gap is very small and, as already noted  
\cite{Sliwa:2024_PRB}, can be enlarged by tilting magnetization away 
from the growth direction or by assuming, for instance, a larger 
magnitude of $N_0\alpha = 0.4$\,eV. Under these conditions, ${\cal{C}} 
=1$ in this narrow  $d_{\text{QW}}$ range, in which the conduction band 
consists of H$_{1-}$ and E$_{1+}$ subbands, so that the band inversion 
takes place in one spin channel. Another topological phase transition 
occurs upon varying $\langle S\rangle$, as in the inverted band region 
and if $\langle S\rangle \rightarrow 0$, the conduction band is formed 
by H$_{1\pm}$ resulting in ${\cal{C}} =0$. For instance, for 
$d_{\text{QW}} =13$\,nm, this phase transition occurs at $|\langle 
S\rangle| = 0.4$. 
In the case of Hg$_{1-x}$Mn$_x$Te with $x =0.02$ and $\langle S\rangle 
=-5/2$ we obtain ${\cal{C}} = 1$ for $8.5 < d_{\text{QW}} < 9.5$\,nm 
and ${\cal{C}} = 3$ for $d_{\text{QW}} \ge 10$\,nm, with the standard 
sign convention $\rho_{yx} = h/{\cal{C}}e^2$. 

\begin{figure*}[tbh]
    \includegraphics[width=0.333\textwidth]{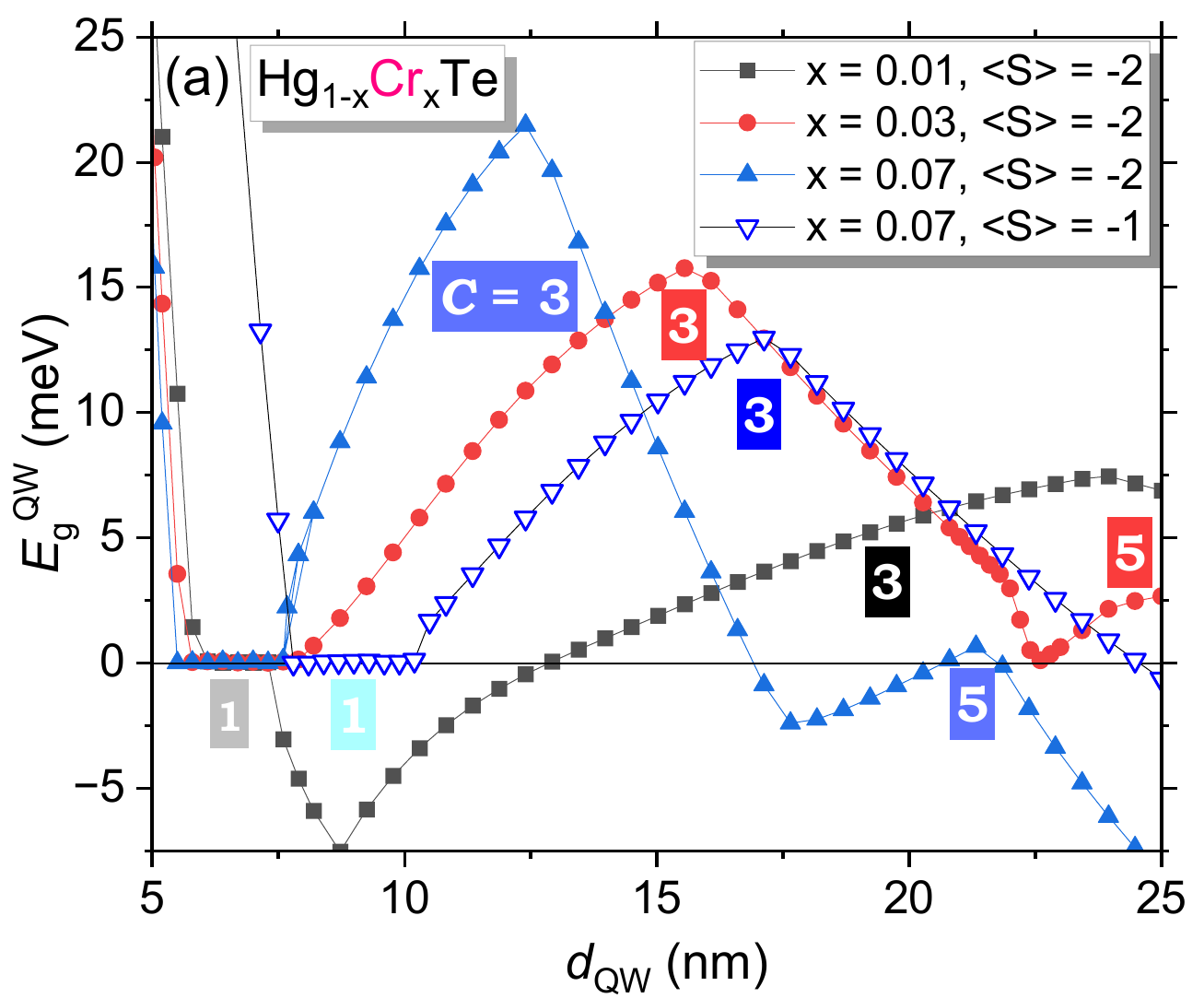}%
  \hfill
    \includegraphics[width=0.315\textwidth]{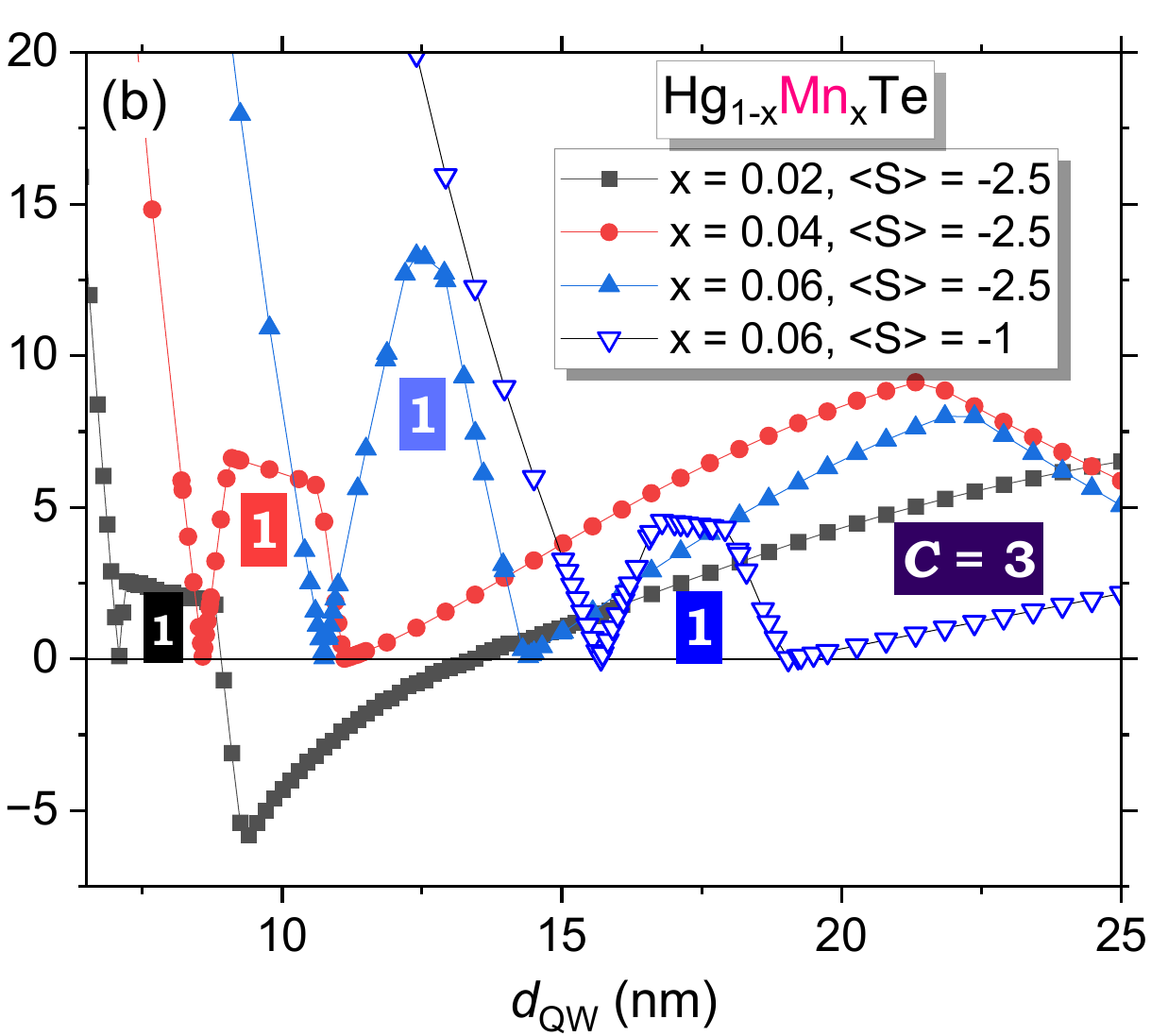}%
  \hfill
\includegraphics[width=0.319\textwidth]{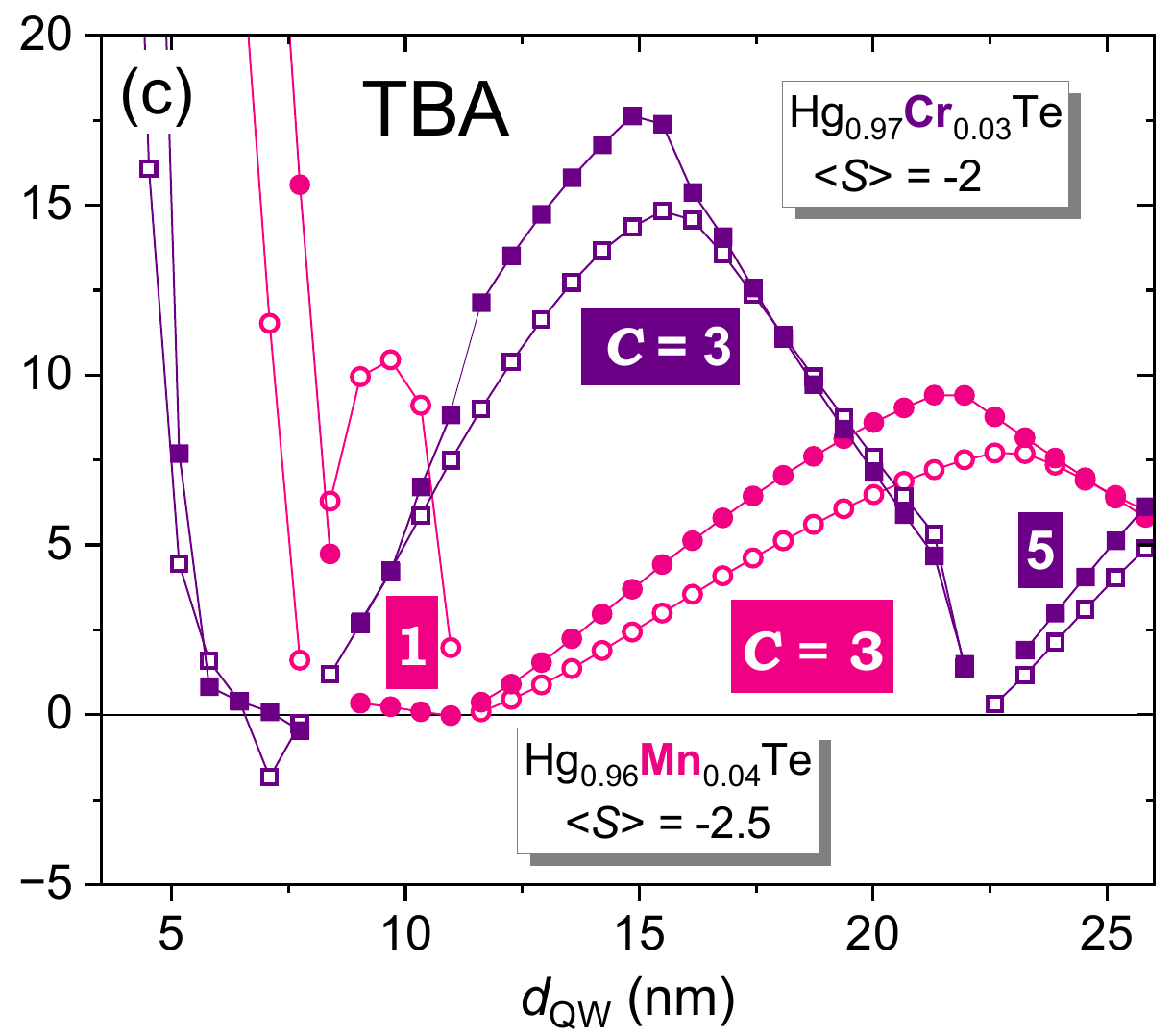}%
 \caption{Energy gaps $E_{\text{g}}^{\text{QW}}$ as functions of QW 
 thickness $d_{\text{QW}}$ of (001) 
 Hg$_{1-x}$Cr(Mn)$_x$Te/(Cd$_{0.7}$Hg$_{0.3}$)$_{1-x}$Cr(Mn)$_x$Te 
 quantum wells  assuming full spin polarization of magnetic ions 
 ($\langle S\rangle = - 2$ and $-2.5$, respectively) or $\langle 
 S\rangle = - 1$ for magnetization along [001]. The data points have 
 been obtained by the envelope function method (a,b) or the 
 tight-binding approximation for QWs comprising even numbers of 
 half-layers (c), where squares are for (Hg,Cr)Te and dots for 
 (Hg,Mn)Te. Anions form the QW boundaries. Filled and open symbols show 
 results for the present and previously published tight-binding 
 parametrizations \cite{Tarasenko:2015_PRB}, respectively. The 
 calculated Chern numbers ${\cal{C}}$ corresponding to particular 
 topological regions demarkated by negative band gaps (a,b) or broken lines (c) are also indicated.}
\label{fig:Eg_HgCrTe}
\end{figure*}

To investigate the effects of disorder, we have employed the Kwant 
package \cite{Groth:2014_NJP} for the six-band Hamiltonian discretized 
on a square lattice
with the lattice constant $a = 2$\,nm and evaluate the two-terminal 
conductance $G$ of a strip of length $L_x$ and width $L_y$.  On-site 
disorder is assumed to be uniformly distributed in the energy window 
$[-W/2, W/2]$. As shown in Fig.~\ref{fig:kwant}, 
away from the narrow conductance minimum associated with finite-width effects, 
the conductance plateau at $G=3e^2/h$ persists for disorder strengths up to $W=10$ meV
for Hg$_{0.97}$Cr$_{0.03}$Te with $d_{\text{QW}}= 13$\,nm.   

{\it Quantitative results.}
Because of strong interactions between QW subbands and an important 
role played by the interfaces, an exact determination of the 
topological phase diagrams requires going beyond BHZ-type models. We 
consider a single symmetric  (001) QW of HgTe with 
Cd$_{0.7}$Hg$_{0.3}$Te barriers of thickness $d_{\text{b}} = 30$\,nm 
containing either Cr or Mn ions uniformly distributed across the whole 
structure.   Furthermore, we employ the regularization and use the open 
boundary conditions, i.e., the eight envelope functions $f_i(z)$ are 
expanded in a series of $c_i^{(n)}\sin[n\pi(1/2+ z/L_z)]$ functions, 
where $L_z = 2d_{\text{b}} + d_{\text{QW}}$ and $c_i^{(n)}$ are 
determined by the diagonalization procedure. We have found that 
retaining terms up to $n=50$ ensures numerical convergence, which means 
that the 300 lowest-energy subbands form the QW valence band, whereas 
the remaining 100 constitute the conduction band. 

\begin{figure}  
    
\includegraphics[width=0.8\columnwidth]{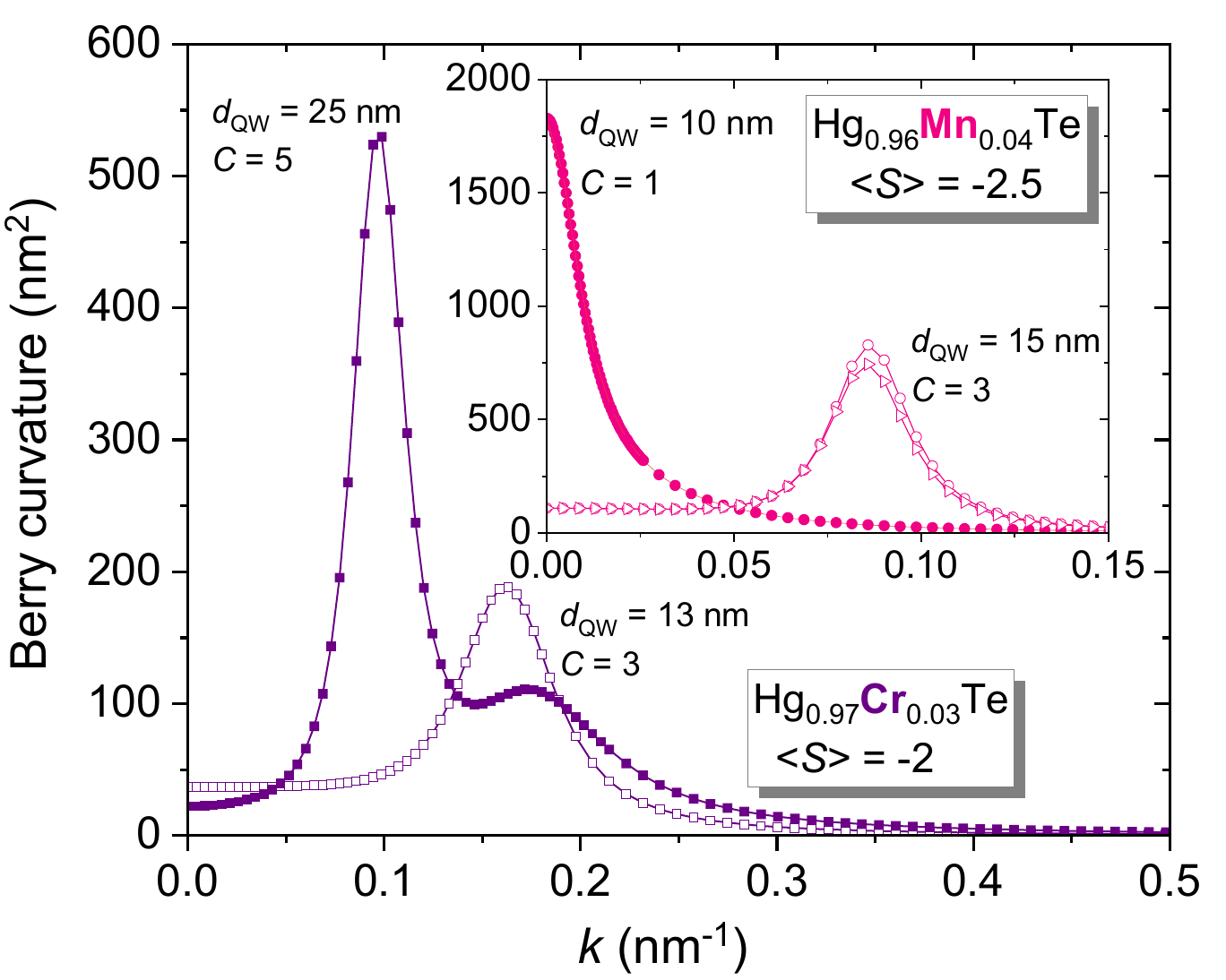}
   \caption{Berry curvature $\Omega(k_x,k_y)$ from the \kp method for Hg$_{0.97}$Cr$_{0.03}$Te and Hg$_{0.96}$Mn$_{0.04}$Te (inset) QWs with full spin polarizations of magnetic ions as a function of the in-plane wave vector $k\|[11]$  (squares and dots) and $k\|[10]$  (triangles) for thicknesses $d_{\text{QW}}$ corresponding to the  Chern number ${\cal{C}} = 1$, 3, and 5.}
       \label{fig:Berry}
\end{figure}

Figure~\ref{fig:Eg_HgCrTe} shows the magnitude of the energy gap for  
Cr- and Mn-doped structures as a function of $d_{\text{QW}}$ for 
various TM concentrations $x$, determined by the \kp and 
TBA methods.  Except for the lowest $d_{\text{QW}}$ values, 
the gap is indirect, with its minimum occurring along $k\| 
\langle11\rangle$, as already noted for $\langle S\rangle =0$ 
\cite{Novik:2005_PRB}. In the presence of TM spin polarization, 
$\langle S\rangle \ne 0$, distinct topological phase boundaries
separate regions with 
different Chern numbers  ${\cal{C}} =0$, 1, 3, or 5.  Upon reducing the 
magnetic-ion concentration or spin polarization (i.e., $x$ or $|\langle 
S\rangle|$) at given $d_{\text{QW}}$, the topological phase transition 
from ${\cal{C}} =1$ and 3 to ${\cal{C}} =0$ is predicted. While the 
Berry curvature $\Omega_z(k_x,k_y)$ is concentrated near $k =0$ for the  
${\cal{C}} = 1$ case \cite{Sliwa:2024_PRB}, $\Omega_z(k_x,k_y)$ forms 
additionally nodal rings in the ${\cal{C}} = 3$ and 5 phases, 
as shown in Fig.~\ref{fig:Berry}.

We have found that the  ${\cal{C}} = 1$ phase is rather  fragile in the 
case of (Hg,Cr)Te QWs. Due to the large magnitude of $N_0\beta$ in 
(Hg,Cr)Te, this phase appears when Cr ions are confined to the QW 
\cite{Sliwa:2024_PRB}. However, this phase disappears upon including, 
for instance, bulk inversion asymmetry (BIA) terms up to $k^2$ 
\cite{Winkler:2003_B,Beugeling:2025_SPC} or when Cr ions are also 
present in the barriers, as shown in Fig.~\ref{fig:Eg_HgCrTe}(a). Under 
these conditions, the hole-like E$_{1-}$ subband moves up and crosses  
electron-like E$_{1+}$ subband, which  results in 
$E_{\text{g}}^{\text{QW}} = 0$. Furthermore, if spin polarization of 
the magnetic ions requires the presence of an external magnetic field, 
field-induced spin splitting of the E$_1$ subband will also contribute 
to an upward shift of E$_{1-}$ to the conduction band. In contrast, the 
existence of the ${\cal{C}} = 3$ regime is robust against such 
variations in parameters and model assumptions, including the presence 
or absence of the BIA terms.

{\it Conclusions and outlook.} Our results establish a microscopic 
mechanism for the emergence of high-Chern-number phases in magnetically 
doped semiconductor quantum wells. The quadratic coupling between 
light- and heavy-hole states generates a gapped nodal loop that 
contributes two units to the Chern number. Calculations employing two 
complementary multiband approaches demonstrate that the resulting 
${\cal{C}} = 3$ phase is robust against variations in structural and 
material parameters and theoretical approximations. The relatively 
large topological gap, together with the typically low density of 
in-gap states in HgTe quantum wells, offers prospects for improved 
thermal and current stability of the quantized Hall resistance 
$R_{yx}=h/(3e^2)$. The realization of this phase at zero external 
magnetic field requires spontaneous out-of-plane spin polarization. 
Furthermore, the predicted transitions between phases with different 
Chern numbers provide opportunities for probing band structure 
parameters and developing quantum sensors \cite{Sarkar:2022_PRL} and 
switches of dissipationless currents.

{\it Acknowledgments.}
This research was partially supported by the Foundation for Polish 
Science project ”MagTop” no.~FENG.02.01-IP.05-0028/23 co-financed by 
the European Union from the funds of Priority 2 of the European Funds 
for a Smart Economy Program 2021-2027 (FENG) and by
funds from the state budget allocated by the Minister of Science 
(Polska) as part of the Polish Metrology II programme project 
no.~PM-II/SP/0012/2024/02 amount of funding 944,900.00 PLN, total 
project value PLN 944,900.00. 
I.\,W.\,C. acknowledges support from the National Science Center 
(Poland) OPUS Grant No. 2021/42/B/ST3/04475.

{\it Data availability.}
The computational results appearing in the figures are openly available in Ref.~\cite{zenodo}.

%

\end{document}